\documentclass[twocolumn,amsmath]{aastex702}

\shorttitle{Long-term evolution of PSR~J2021+3651}
\shortauthors{Wang et al.}

\begin{document}

\title{Long-term evolution of PSR~J2021+3651 with nearly 18 yr of Fermi-LAT observations}

\correspondingauthor{Xiang-Hua Li and Ze-Jun Jiang}

\author[orcid=0009-0001-7213-2235]{Xian-Ao Wang}
\affiliation{Department of Astronomy, Key Laboratory of Astroparticle Physics of Yunnan Province, Yunnan University, Kunming 650091, People's Republic of China}
\affiliation{School of Physics and Astronomy, Sun Yat-sen University, Zhuhai 519082, People's Republic of China}
\email{1334393099@qq.com}

\author{Xiang-Hua Li}
\affiliation{Department of Astronomy, Key Laboratory of Astroparticle Physics of Yunnan Province, Yunnan University, Kunming 650091, People's Republic of China}
\email[show]{xhli@ynu.edu.cn}

\author{Ze-Jun Jiang}
\affiliation{Department of Astronomy, Key Laboratory of Astroparticle Physics of Yunnan Province, Yunnan University, Kunming 650091, People's Republic of China}
\email[show]{zjjiang@ynu.edu.cn}

\author{Long Ji}
\affiliation{School of Physics and Astronomy, Sun Yat-sen University, Zhuhai 519082, People's Republic of China}
\affiliation{CSST Science Center for the Guangdong-Hong Kong-Macau Greater Bay Area, Zhuhai 519082, People's Republic of China}
\email{jilong@mail.sysu.edu.cn}

\author{Ming-Yu Ge}
\affiliation{State Key Laboratory of Particle Astrophysics, Institute of High Energy Physics, Chinese Academy of Sciences, Beijing 100049, China}
\email{gemy@ihep.ac.cn}

\author{Erbil G\"ugercino\u{g}lu}
\affiliation{School of Arts and Sciences, Qingdao Binhai University, Qingdao 266555, People's Republic of China}
\email{egugercinoglu@gmail.com}

\begin{abstract}
We present a timing and spectral study of PSR~J2021$+$3651 using nearly 18~yr of Fermi Large Area Telescope observations. Four large glitches are identified near MJD 55110, 57200, 58668, and 60289, {labeled G1--G4 chronologically,} with fractional frequency changes spanning $(1.19$--$3.07)\times10^{-6}$. { Bayesian model comparison favors a shared fractional moment of inertia for the nonlinear creep region across G1--G4 over glitch specific values, determined to be $(5.4\pm0.1)\times10^{-3}$.} For G1 and G2, the timing model recovery fractions are consistent with the fitted linear response fractional moments of inertia. {The nonlinear offset time, which characterizes the waiting time for rebuilding the rotational lag between the superfluid and the crust after the glitch, is close to the following inter-glitch interval for both events.} No significant contemporaneous or lagged correlation between the GeV flux and the magnitude of the spin frequency derivative is detected, and the phase-averaged spectrum is described by {a power law with a subexponential cutoff}. {Phase-resolved spectroscopy shows that} the second main peak is harder than the first; the bridge is spectrally non-uniform, and {trailing-side softening is more pronounced in the second peak}.
\end{abstract}


\section{Introduction}

Rotation-powered pulsars are rapidly rotating, magnetized neutron stars whose magnetospheric emission and relativistic outflows are ultimately powered by the loss of rotational kinetic energy. Young and energetic pulsars commonly launch relativistic winds that, when confined by their surroundings, inflate pulsar wind nebulae (PWNe). These systems therefore provide important laboratories for studying magnetospheric radiation, relativistic winds, particle acceleration, and particle transport over a broad energy range \citep{2006ARA&A..44...17G}. Many young pulsars also exhibit timing noise and glitches, with the latter providing rare observational constraints on angular-momentum exchange between the observable, electromagnetically coupled component and more weakly coupled superfluid components in the stellar interior \citep{2011MNRAS.414.1679E,2015IJMPD..2430008H,2022RPPh...85l6901A}.

Within the superfluidity interpretation, glitches and their post-glitch recoveries are associated with the dynamics of quantized vortices. {A two-component hydrodynamic model describes recovery through Ekman pumping and mutual friction, accounting for quasi-exponential relaxation in Vela and recovery overshoot in the Crab pulsar} {\citep{2010MNRAS.409.1253V}}. {Another approach focuses on the dynamics of pinned quantized vortices}, with the vortex creep model being one of the primary frameworks. As the external torque spins down the coupled component, thermally activated outward creep of pinned vortices allows the superfluid to spin down and mediates angular-momentum exchange between the superfluid and the coupled component. If the difference in angular velocity reaches the threshold for triggering collective unpinning, the angular momentum stored in the superfluid is transferred to the crust, thereby inducing a glitch. The subsequent relaxation is then interpreted as the re-establishment of the perturbed creep and coupling conditions \citep{1984ApJ...276..325A,1989ApJ...346..823A,2015IJMPD..2430008H,2022Univ....8..641Z}. The precise glitch trigger and detailed recovery dynamics are not uniquely established, however. Within this framework, there is also the inward motion of vortices triggered by starquakes, which accounts for phenomena such as anomalous recovery and delayed acceleration \citep{2015MNRAS.449..933A}.

PSR~J2021$+$3651 is a young and energetic pulsar that was proposed as a likely counterpart of the previously unidentified high-energy source 2CG~075$+$00, also cataloged as GeV~J2020$+$3658 and 3EG~J2021$+$3716 \citep{2002ApJ...577L..19R,2008ApJ...688L..33H}. A targeted Arecibo search toward the hard X-ray source AX~J2021.1$+$3651 led to the discovery of radio pulsations with a spin period $P\simeq104$~ms and a characteristic age $\tau_{\rm c}\simeq17$~kyr \citep{2002ApJ...577L..19R}. Subsequent timing observations revealed significant timing noise and large glitches \citep{2004ApJ...612..389H,2011MNRAS.414.1679E}.

{Gamma-ray} pulsations were first detected with AGILE and were subsequently firmly established with the \textit{Fermi} Large Area Telescope (LAT) \citep{2008ApJ...688L..33H,2009ApJ...700.1059A}. The first dedicated LAT analysis, based on approximately five months of observations, measured a double-peaked gamma-ray profile with a peak separation of $0.468$ {in phase}, showed that the first peak {(P1)} weakened relative to the second {(P2)} with increasing energy, and described the phase-averaged pulsed spectrum with an exponentially cut off power law. The detection of emission above 10~GeV and the absence of a sharp super-exponential cutoff favored an outer-magnetospheric origin over a near-surface polar-cap origin \citep{2009ApJ...700.1059A}.

{ X-ray observations resolve PSR~J2021$+$3651 from the surrounding Dragonfly PWN and reveal thermal and nonthermal components in the pulsar spectrum \citep{2004ApJ...612..389H,2008ApJ...680.1417V}. The nearly edge-on torus and jet morphology provides a geometrical constraint for pulse-profile modeling \citep{2008ApJ...680.1417V}, while X-ray pulsations have also been detected \citep{2009ApJ...700.1059A,2018ApJ...868L..29L}. The distance remains uncertain: dispersion-based estimates suggest $D\gtrsim10$~kpc \citep{2002ApJ...577L..19R,2004ApJ...612..389H}, whereas X-ray and extinction studies favor distances of a few kiloparsecs \citep{2008ApJ...680.1417V,2015ApJ...802...17K}. This uncertainty affects estimates of the source luminosity.}

In this work, we use LAT observations spanning nearly 18~yr to address three related questions: recovery processes following the {four} glitches observed by LAT {and whether they share a common effective nonlinear creep fraction}; a possible relationship between the flux and the magnitude of the spin frequency derivative; and {whether the spectra of the bridge and the two main peaks vary with phase}. {The phase-resolved analysis extends the first dedicated LAT study by examining spectral variations within the broad peak and bridge regions considered in that work} \citep{2009ApJ...700.1059A}. Section~\ref{sec:data_processing} describes the analysis, Section~\ref{sec:results} presents the results, Section~\ref{sect:discussion} discusses their implications, and Section~\ref{sec:Summary} summarizes the main conclusions.

\section{Data Reduction and Analysis}

\label{sec:data_processing}

The LAT on board the \textit{Fermi Gamma-ray Space Telescope} is a pair-conversion {gamma-ray} detector sensitive from about 20~MeV to beyond 300~GeV \citep{2009ApJ...697.1071A}. We analyzed Pass~8 Release~3 SOURCE-class data (\texttt{evclass=128}, \texttt{evtype=3}) collected between 2008 August 4 and 2026 May 25 \citep{2013arXiv1303.3514A,2018arXiv181011394B}. {Here, \texttt{evclass=128} balances effective area against background contamination, while \texttt{evtype=3} includes both front and back conversion events to maximize photon statistics.} We restricted the likelihood and timing analyses to 0.2--100~GeV. The 200~MeV lower threshold limits source-confusion and diffuse-background systematics in the complex Cygnus region. {The upper limit was set to 100~GeV because photon statistics above this energy are insufficient for reliable spectral constraints.} It also retains substantial overlap with the energy range used in the first dedicated LAT study of the source \citep{2009ApJ...700.1059A}. We generated good time intervals with \texttt{gtmktime} using \texttt{DATA\_QUAL>0 \&\& LAT\_CONFIG==1} {to select valid science data under nominal instrument operation and ensure consistent exposure,} and excluded events with zenith angles greater than $90^\circ$ {to suppress contamination from Earth's limb.}

\subsection{Spectral analysis}

The phase-averaged analysis was performed with \texttt{Fermipy} and \texttt{Fermitools} \citep{2017ICRC...35..824W}. We constructed a $15^\circ\times15^\circ$ region of interest (ROI) centered on PSR~J2021$+$3651 at R.A. $=305.27275^\circ$ and decl. $=36.8513^\circ$ \citep{2009ApJ...700.1059A}. Events were binned with $0.1^\circ$ pixels and five logarithmic energy bins per decade, using the \texttt{P8R3\_SOURCE\_V3} instrument response functions. The sky model contained all sources from the 14-yr Fermi-LAT source catalog (4FGL-DR4) within $15^\circ$, together with the \texttt{gll\_iem\_v07.fits} Galactic diffuse model and the \texttt{iso\_P8R3\_SOURCE\_V3\_v1.txt} isotropic component \citep{2016ApJS..223...26A,2023arXiv230712546B}. The spectrum of PSR~J2021$+$3651 was modeled with the \texttt{PLSuperExpCutoff4} (PLEC4) function used in the Third Fermi-LAT Catalog of Gamma-Ray Pulsars (3PC; \citealt{2023ApJ...958..191S}): 
\begin{equation}
\frac{dN}{dE}=\left\{
\begin{array}{@{}l@{}}
\displaystyle N_0\left(\frac{E}{E_0}\right)^{n(E)}
\\[-0.3ex]
\multicolumn{1}{@{}r@{}}{\text{for }|bx|<10^{-2},}
\\[0.8ex]
\displaystyle N_0\left(\frac{E}{E_0}\right)^{\gamma_0+d/b}\exp\!\left[\frac{d}{b^2}\left\{1-\left(\frac{E}{E_0}\right)^b\right\}\right]
\\[-0.3ex]
\multicolumn{1}{@{}r@{}}{\text{otherwise}.}
\end{array}
\right.
\label{eq:plec4}
\end{equation}

where $x=\ln(E/E_0)$ and
\begin{equation}
n(E)=\gamma_0-\frac{d}{2}x-\frac{db}{6}x^2-\frac{db^2}{24}x^3.
\end{equation}

$N_0$, $E_0$, { $\gamma_0$,} $d$, and $b$ correspond to \texttt{Prefactor}, \texttt{Scale}, {\texttt{IndexS},} \texttt{ExpfactorS}, and \texttt{Index2}, { respectively, in the \texttt{Fermitools} model definition and fitting output. The normalization $N_0$ is the flux density at the reference energy $E_0$. The local spectral index at $E_0$ is $\gamma_0$, corresponding to a photon index $\Gamma_{\rm S}=-\gamma_0$; $d$ describes the local spectral curvature at $E_0$, and $b$ controls the shape of the exponential cutoff.} We fixed $E_0=1904.7011$~MeV and $b=0.32\pm0.05$ at their catalog values and fitted $N_0$, { $\gamma_0$ (equivalently, $\Gamma_{\rm S}$),} and $d$. {Further details are provided in the Fermi Science Support Center documentation and by \citet{2022ApJS..260...53A}.}\footnote{\url{https://fermi.gsfc.nasa.gov/ssc/data/analysis/}}

The likelihood test statistic {(TS)} is 
\begin{equation}
{\rm TS}=2\ln\left(\frac{\mathcal{L}_1}{\mathcal{L}_0}\right),
\end{equation} 
where $\mathcal{L}_1$ and $\mathcal{L}_0$ are the maximum likelihoods with and without the source \citep{1996ApJ...461..396M}. After an initial optimization, sources with ${\rm TS}<25$ were fixed. In the final broadband fit, the normalizations of remaining sources within $5^\circ$ and both diffuse components were free, while the spectral shapes of field sources and all parameters beyond $5^\circ$ were fixed. Model parameters and integrated fluxes were obtained from the broadband fit. To display the spectral energy distribution (SED), we then performed a bin-by-bin likelihood analysis over 0.2--100~GeV, reporting upper limits for bins with ${\rm TS}<25$. In the SED, the fitted model is shown as a dashed extrapolation between 100 and 200~MeV.

The long-term light curve used 45-d bins. We searched for contemporaneous and lagged correlations between the phase-averaged energy flux and the magnitude of the spin frequency derivative using the locally normalized cross-correlation function (LCCF; \citealp{2014MNRAS.445..437M}). Flux bins crossing a glitch epoch were excluded, and the remaining flux and $|\dot{\nu}|$ measurements were divided into the five timing segments bounded by the four glitches. Within each segment, the measurements were converted to fractional deviations from their inverse-variance-weighted means,
\begin{equation} 
x_i=\frac{F_{\gamma,i}-\langle F_\gamma\rangle_{s(i)}}{\langle F_\gamma\rangle_{s(i)}},
\qquad y_j=\frac{|\dot{\nu}_j|-\langle|\dot{\nu}|\rangle_{s(j)}}{\langle|\dot{\nu}|\rangle_{s(j)}}. 
\end{equation} 

{ $F_{\gamma,i}$ is the $i$th energy flux measurement, $\nu$ is the spin frequency, $\dot{\nu}$ is the spin frequency derivative, and $|\dot{\nu}|$ is its magnitude, with $j$ indexing the timing measurements. The indices $s(i)$ and $s(j)$ identify the corresponding timing segments, and the angle brackets denote the weighted means within those segments.} Only measurements belonging to the same timing segment were paired. For each lag bin centered at $\tau$, we calculated
\begin{equation}
{\rm LCCF}(\tau)=\frac{1}{M_{\tau}}\sum_{(i,j)\in\mathcal{P}_{\tau}}\frac{(x_i-\overline{x}_{\tau})(y_j-\overline{y}_{\tau})}{\sigma_{x,\tau}\sigma_{y,\tau}},
\label{eq:lccf}
\end{equation}
{ where $\tau$ denotes the time lag, $\mathcal{P}_{\tau}$ contains the measurement pairs in that lag bin, and $M_{\tau}$ is their number. The quantities $\overline{x}_{\tau}$ and $\overline{y}_{\tau}$ are the means of the paired $x_i$ and $y_j$ values, and $\sigma_{x,\tau}$ and $\sigma_{y,\tau}$ are their corresponding standard deviations.} We used 45-d lag bins centered between $-180$ and $180$~d; positive lag means that the flux follows variations in the magnitude of the spin frequency derivative. Global significance was evaluated using $10\,000$ within-segment permutations of the flux residuals. The complete lag scan was repeated for every permutation, with $\max_{\tau}|{\rm LCCF}(\tau)|$ used as the test statistic. {This statistic tests flux--timing correlations and is distinct from the likelihood ratio TS used to assess source detection.}

\subsection{Timing analysis}

\label{sect:TimingAnalysis}

Photon arrival times were transformed to the Solar System barycenter with \texttt{gtbary} {\citep{2019ascl.soft05011F}}, the spacecraft file, and the JPL DE405 ephemeris. The four glitch epochs are near MJD~55110, 57200, 58668, and 60289 \citep{2011MNRAS.414.1679E,2022MNRAS.510.4049B}\footnote{\url{https://www.jb.man.ac.uk/~pulsar/glitches/gTable.html}}. {We label the four glitches G1--G4 in chronological order.} The LAT data were divided into five timing segments: one before G1, three between successive glitches, and one after G4. Within each segment, barycentric times of arrival (TOAs) were fitted with \texttt{tempo2} \citep{2006MNRAS.369..655H}. The rotational phase was represented by
\begin{equation}
\phi(t)=\phi_0+\nu_0(t-t_{\rm ref})+\frac{1}{2}\dot{\nu}_0(t-t_{\rm ref})^2+\frac{1}{6}\ddot{\nu}_0(t-t_{\rm ref})^3,
\end{equation}
{ where $\phi_0$ is the phase at the reference epoch $t_{\rm ref}$, and $\nu_0$, $\dot{\nu}_0$, and $\ddot{\nu}_0$ are the spin frequency and its first and second time derivatives at that epoch.} For $\Delta t=t-t_{\rm g}>0$, { where $t_{\rm g}$ is the glitch epoch,} the standard glitch contribution was
\begin{equation}
\begin{aligned}
\phi_{\rm g}(t)={}&\Delta\phi+\Delta\nu_{\rm p}\Delta t+\frac{1}{2}\Delta\dot{\nu}_{\rm p}\Delta t^2\\
&+\Delta\nu_{\rm d}\tau_{\rm d}\left[1-\exp\left(-\frac{\Delta t}{\tau_{\rm d}}\right)\right].
\end{aligned}
\label{eq:glitch_phase_model}
\end{equation}
{ $\Delta\phi$ is a phase offset at the glitch epoch, $\Delta\nu_{\rm p}$ and $\Delta\dot{\nu}_{\rm p}$ are the permanent changes in spin frequency and its first derivative, and $\Delta\nu_{\rm d}$ and $\tau_{\rm d}$ are the initial amplitude and decay timescale of the exponentially recovering frequency component.} The last term was omitted when no {exponential recovery component} was required. Thus $\Delta\nu=\Delta\nu_{\rm p}+\Delta\nu_{\rm d}$ {is the total instantaneous frequency change}, and $Q=\Delta\nu_{\rm d}/\Delta\nu$ {is the recovery fraction associated with the exponential component} \citep{2013MNRAS.429..688Y,2022Univ....8..641Z}. Template cross-correlation and TOA uncertainty estimation followed the procedure used in our LAT timing study of PSR~J1838$-$0655 \citep{2025ApJ...992....5W}.
Local $\nu$ and $\dot{\nu}$ were measured {from nonoverlapping groups of 5--8 TOAs}. 

Bayesian evidence values were evaluated with nested sampling using \texttt{dynesty} \citep{2020MNRAS.493.3132S},
\begin{equation}
Z=\int\mathcal{L}(\boldsymbol{\theta})\,\pi(\boldsymbol{\theta})\,d\boldsymbol{\theta},
\label{eq:evidence_definition}
\end{equation}
{ where $\boldsymbol{\theta}$ is the model parameter vector and $\pi(\boldsymbol{\theta})$ is its prior density.} The nested-sampling runs used 600 live points and the \texttt{dynesty} stopping criterion \texttt{dlogz=0.1}.

{ Using Bayesian evidence, we compared a model with one shared $I_{\rm a}/I_{\rm c}$ for G1--G4 against a model with an independent fraction for each glitch.} { $I_{\rm a}$ is the effective moment of inertia of the superfluid region undergoing nonlinear vortex creep, and $I_{\rm c}$ is that of the stellar component effectively coupled on the recovery timescale.} {We define} $\Delta\ln Z=\ln Z_1-\ln Z_0$, { where $Z_1$ and $Z_0$ are the evidences for the shared and independent fraction models, respectively; positive values favor the shared model.} The two models used identical priors for all parameters common to them, a uniform prior $10^{-4}<I_{\rm a}/I_{\rm c}<2\times10^{-2}$ {for the shared fraction or independently for each of the four fractions}.

Event-specific posterior sampling used \texttt{emcee} \citep{2013PASP..125..306F}. { Unless otherwise stated, parameter uncertainties are quoted at the $1\sigma$ level; for posterior estimates, these intervals are defined by the 16th and 84th percentiles.}

\subsection{Phase-resolved spectroscopy}
\label{sect:PhaseResolved}

The phase regions were defined from the mission-integrated 0.2--100~GeV pulse profile. We fitted three Lorentzian components,
\begin{equation}
M(\phi)=c+\sum_{i=1}^{3}\frac{A_i}{1+[\Delta\phi_i/w_i]^2},
\end{equation}
where $\Delta\phi_i=[(\phi-\phi_i+0.5)\bmod1]-0.5$. { $c$ is a constant baseline, while $A_i$, $\phi_i$, and $w_i$ are the amplitude above the baseline, central phase, and half width at half maximum of the $i$th Lorentzian component, respectively.} Two narrow components describe P1 and P2, while the third, broad component is a phenomenological description of bridge emission and is not interpreted as a third main peak. In this parameterization, the full width at half maximum is ${\rm FWHM}_i=2w_i$ and $W_{10,i}=6w_i$, where $W_{10,i}$ is the full width at 10 percent of the peak maximum {above the baseline}. { The $W_{10}$ phase ranges adopted for the pulse-integrated spectra are $[0.1610,0.2577)$ for P1 and $[0.6175,0.7384)$ for P2. The bridge region lies between the two peaks, spanning $[0.2577,0.6175)$.} The interval $[0.7384,0.8692)$ was used as a guard region, and $[0.8692,1.0000)$ as the conservative off-pulse background interval.

We first fitted the off-pulse interval to define a phase-independent local background model at the pulsar position. For each pulsed interval, that background and the remaining ROI model were then fixed. The exposure was scaled by the phase width $\Delta\phi$.

For the integrated P1 and P2 spectra, we derived the SED peak energy and the logarithmic curvature at that peak following the 3PC convention:
\begin{align}
E_{\rm p}&=E_0\left[1+\frac{b(2-\Gamma_{\rm S})}{d}\right]^{1/b},\\
d_{\rm p}&=d\left(\frac{E_{\rm p}}{E_0}\right)^b=d+b(2-\Gamma_{\rm S}).
\label{eq:plec4_diag}
\end{align}
The same quantities were evaluated for the narrow phase bins. Since $E_0$ and $b$ were fixed, uncertainties were propagated from the one-dimensional errors of $\Gamma_{\rm S}$ and $d$; the full covariance between them was not retained in the saved narrow-bin products.

To trace spectral evolution, we used five P1 bins, six bridge bins, and five P2 bins, with boundaries chosen to approximately balance photon statistics within each component. The individual narrow-bin boundaries are encoded by the horizontal phase widths in Fig.~\ref{fig:phase_spectral_evolution}.

\section{Results}
\label{sec:results}

\subsection{Timing evolution and pulse profile}
\label{sec:timing_results}

\begin{figure*}
\centering
\includegraphics[width=\textwidth]{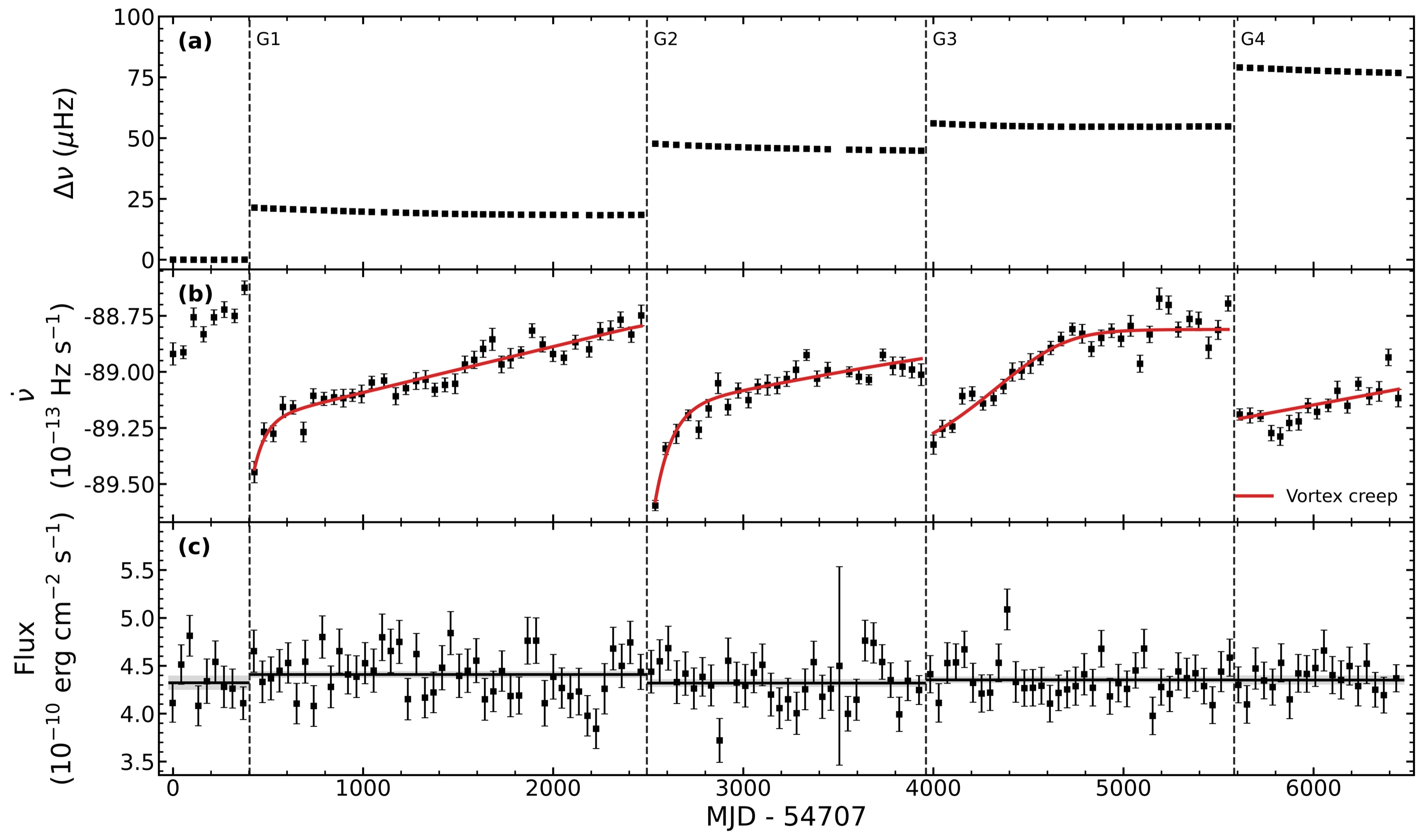}
\caption{Long-term evolution of PSR~J2021$+$3651. Panel {(a)} shows frequency residuals relative to the pre-G1 spin down model. Panel {(b)} shows local $\dot{\nu}$ measurements; red curves are the {G1--G4} vortex creep fits. Panel {(c)} shows 45-d 0.2--100~GeV energy-flux measurements; horizontal segments and gray bands denote the segment means and their $1\sigma$ uncertainties. Dashed vertical lines mark the four glitch epochs.}
\label{fig:evolution}
\end{figure*}

Figure~\ref{fig:evolution} presents the frequency residuals after subtraction of the pre-G1 spin down trend, the local spin frequency derivative, and the 0.2--100~GeV flux. Four major glitches are recovered near MJD~55110, 57200, 58668, and 60289. The principal measured glitch parameters are summarized in Table~\ref{tab:glitch}.

\begin{table*}
\centering
\caption{Principal observables of the four LAT-era glitches. The glitch epochs are bracketed by finite TOA intervals; therefore, formal epoch uncertainties are not listed. The total instantaneous frequency change used in $\Delta\nu/\nu_{\rm g}$ is $\Delta\nu=\Delta\nu_{\rm p}+\Delta\nu_{\rm d}$. { $\nu_{\rm g}$ and $\dot{\nu}_{\rm g}$ are the pre-glitch spin frequency and its first time derivative, respectively.} Quoted parameter errors are statistical $1\sigma$ uncertainties.}
\label{tab:glitch}
\begingroup
\footnotesize
\setlength{\tabcolsep}{3.0pt}
\renewcommand{\arraystretch}{1.05}
\begin{tabular*}{\textwidth}{@{\extracolsep{\fill}}lcccc@{}}
\hline
Parameter & G1 & G2 & G3 & G4\\
\hline
Glitch epoch $t_{\rm g}$ (MJD) & 55110 & 57200 & 58668 & 60289\\
$\Delta\nu_{\rm p}$ ($10^{-6}$ Hz) & $21.32\pm0.02$ & $29.21\pm0.09$ & $11.447\pm0.003$ & $24.29\pm0.02$\\
$\Delta\dot{\nu}_{\rm p}$ ($10^{-14}$ Hz s$^{-1}$) & $-4.79\pm0.09$ & $-4.0\pm0.4$ & $-3.92\pm0.07$ & $-4.7\pm0.4$\\
$\Delta\nu_{\rm d}$ ($10^{-6}$ Hz) & $0.13\pm0.02$ & $0.36\pm0.05$ & -- & --\\
$\tau_{\rm d}$ (d) & $30\pm20$ & $80\pm30$ & -- & --\\
$\Delta\nu/\nu_{\rm g}$ ($10^{-6}$) & $2.226\pm0.003$ & $3.07\pm0.01$ & $1.1879\pm0.0003$ & $2.521\pm0.002$\\
$\Delta\dot{\nu}_{\rm p}/\dot{\nu}_{\rm g}$ ($10^{-3}$) & $5.4\pm0.1$ & $4.5\pm0.4$ & $4.40\pm0.08$ & $5.3\pm0.4$\\
$Q$ ($10^{-3}$) & $6.1\pm0.7$ & $12\pm2$ & -- & --\\
\hline
\end{tabular*}
\endgroup
\end{table*}

The fractional glitch amplitudes range from $1.19\times10^{-6}$ to $3.07\times10^{-6}$, placing all four events in the large-glitch regime, while the permanent fractional spin down rate changes span only $(4.4$--$5.4)\times10^{-3}$. They are comparable to the earlier glitch of PSR~J2021$+$3651 {at MJD~52630.1, with} $\Delta\nu/\nu=2.587\times10^{-6}$, and to large events in young Vela-like pulsars \citep{2004ApJ...612..389H,2011MNRAS.414.1679E,2013MNRAS.429..688Y,2022MNRAS.510.4049B}.

G1 and G2 require exponentially decaying components, with $Q=(6.1\pm0.7)\times10^{-3}$ and $(12\pm2)\times10^{-3}$, respectively. G3 and G4 do not require statistically significant exponential terms in the phase-connected glitch solutions. { The recoveries of all four glitches are analyzed within the vortex creep framework in Section~\ref{sec:vortex_creep}.}

For the pulse profile, the Lorentzian fit gives $\phi_{\rm P1}=0.2094\pm0.0003$ and $\phi_{\rm P2}=0.6779\pm0.0003$, with separation $\Delta\phi=0.4686\pm0.0004$. The P1 and P2 FWHM values are $0.0323\pm0.0009$ and $0.040\pm0.001$, and their $W_{10}$ widths are $0.097\pm0.003$ and $0.121\pm0.003$. The third Lorentzian is a broad, low-amplitude component centered at phase $0.39\pm0.02$; it is used only to represent the bridge pedestal and is not treated as an additional narrow pulse. The peak separation agrees with the early LAT value $0.468\pm0.002$ and the AGILE value $0.47\pm0.01$ \citep{2008ApJ...688L..33H,2009ApJ...700.1059A}.

\begin{figure}[!tbp]
\centering
\includegraphics[
    width=\columnwidth,
    height=0.75\textheight,
    keepaspectratio
]{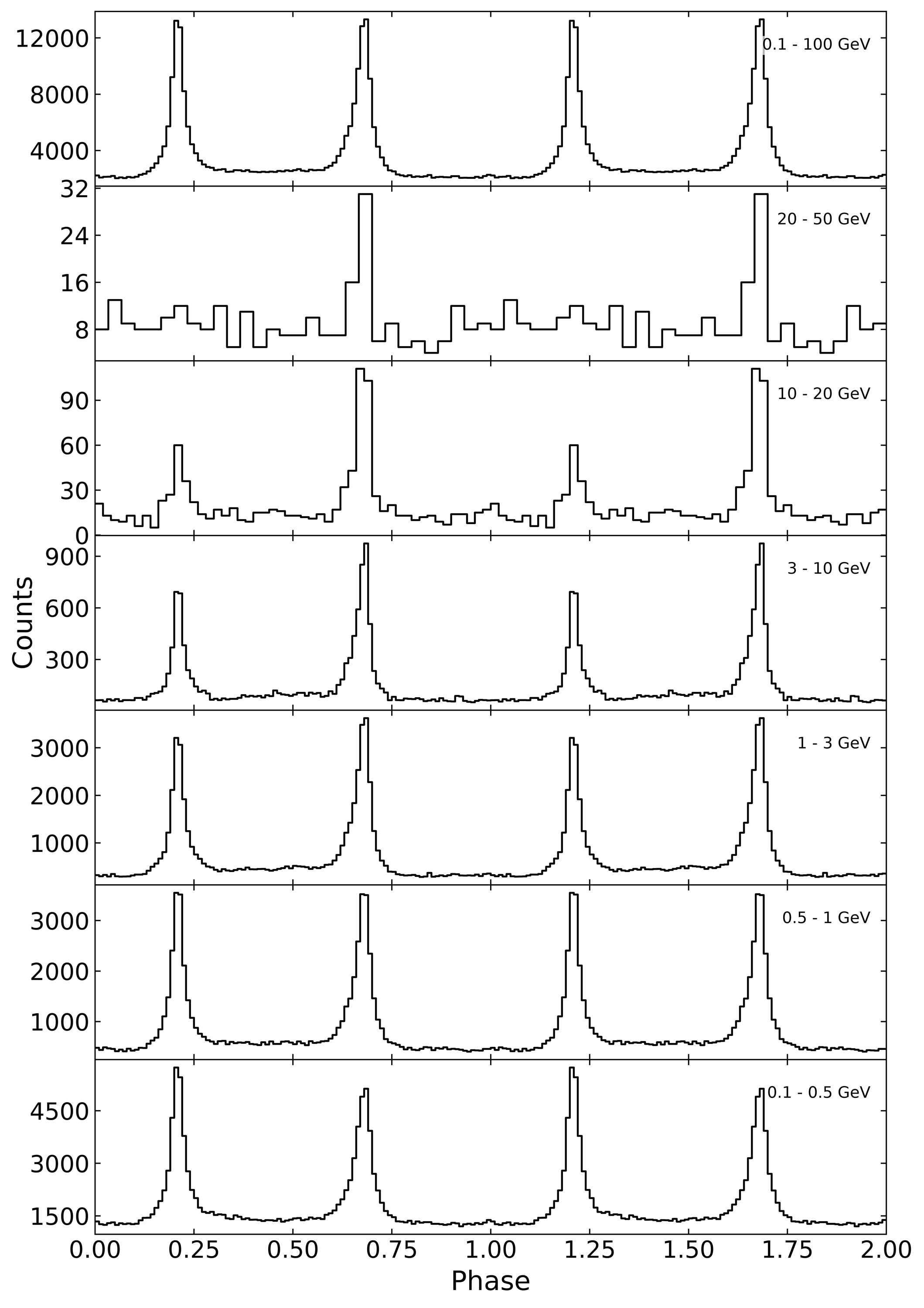}
\caption{{Gamma-ray} pulse profiles within $1^\circ$ of PSR~J2021$+$3651. From top to bottom the panels show {0.1--100~GeV}, 20--50~GeV, 10--20~GeV, 3--10~GeV, 1--3~GeV, {0.5--1~GeV, and 0.1--0.5~GeV}. The total profile and the sub-bands below 10~GeV use 100 phase bins; the 10--20 and 20--50~GeV profiles use 50 and 30 bins, respectively.}
\label{fig:profile}
\end{figure}

Figure~\ref{fig:profile} shows aperture-selected profiles {in several energy bands, with the lowest band extending down to 100~MeV. Below 1~GeV, we use two broad bands, 0.1--0.5 and 0.5--1~GeV, because the finer low-energy bands show no clear changes in profile shape.} P2 becomes progressively more prominent relative to P1 as energy increases, and P1 is no longer apparent in the 20--50~GeV panel. No separate 50--100~GeV panel is shown because of limited photon statistics, although those photons are included in the total {0.1--100~GeV} profile.

{We also folded the 3--79~keV \textit{NuSTAR} events from observation 40660004002 using the Fermi-LAT timing ephemeris, but the resulting pulse profile provides only weak evidence for X-ray pulsations.}

\subsection{SED and flux evolution}
\label{sec:results_sed}

\begin{figure}
\centering
\includegraphics[width=\columnwidth]{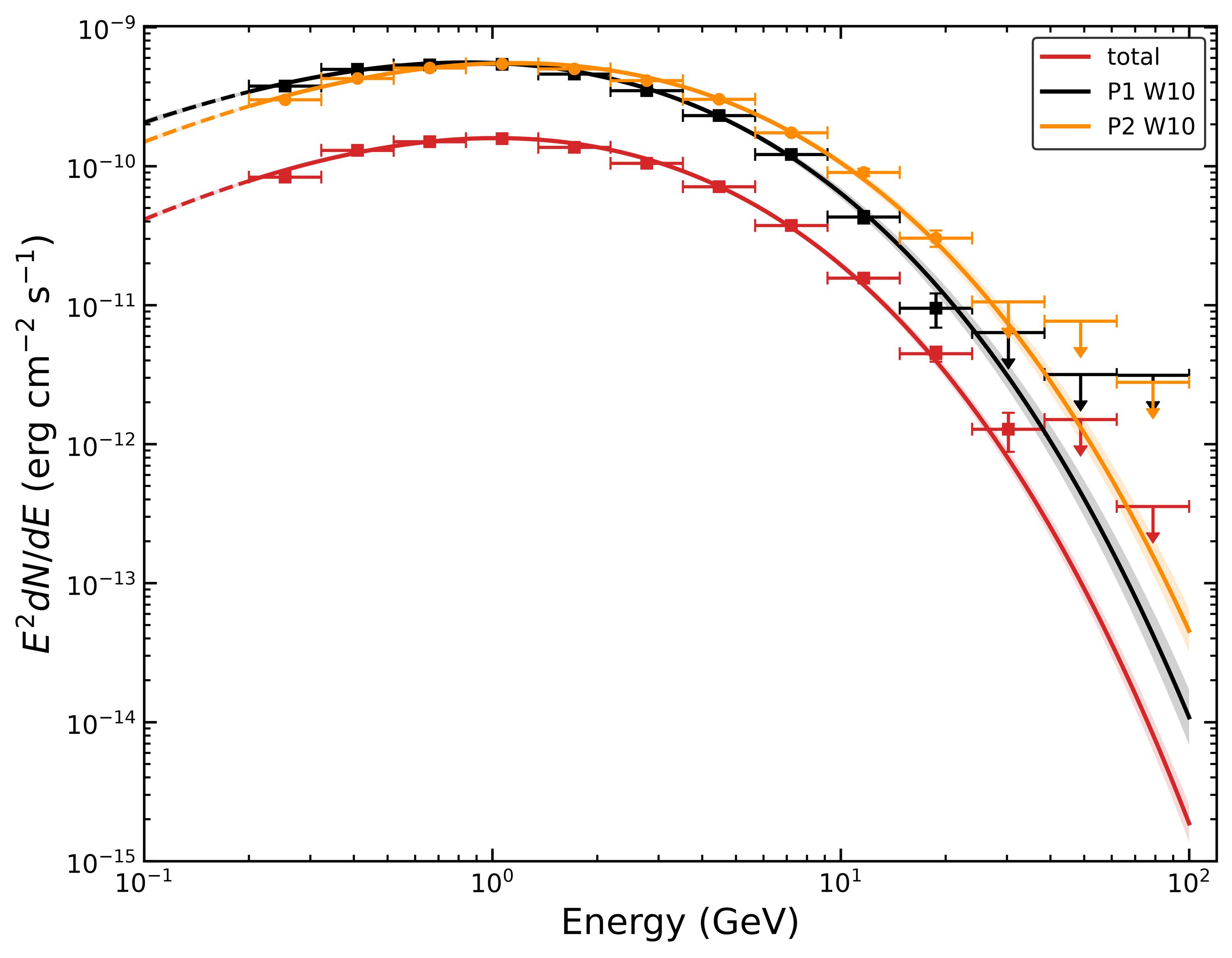}
\caption{Phase-averaged and peak-resolved SEDs. The phase-averaged spectrum and the P1 and P2 $W_{10}$ spectra are shown in red, black, and orange, respectively. {The P1 and P2 spectra are averaged over their respective phase intervals; their contributions to the phase-averaged spectrum are obtained by multiplying by the corresponding phase widths.} Bins with ${\rm TS}<25$ are upper limits. The shaded area represents the $2\sigma$ band, and the dashed line segments below 200~MeV show model extrapolations.}
\label{fig:sed_phase_averaged}
\end{figure}

Figure~\ref{fig:sed_phase_averaged} shows the phase-averaged SED and the P1 and P2 $W_{10}$ spectra at 0.2--100~GeV. The best fitting phase-averaged model gives $N_0=(2.41\pm0.01)\times10^{-11}~{\rm ph~cm^{-2}~s^{-1}~MeV^{-1}}$, $\Gamma_{\rm S}=2.422\pm0.007$, and $d=0.75\pm0.01$, with { $E_0=1904.7011$~MeV and $b=0.32\pm0.05$ fixed at their catalog values}. The model-integrated 0.2--100~GeV photon and energy fluxes are $(3.59\pm0.02)\times10^{-7}~{\rm ph~cm^{-2}~s^{-1}}$ and $(4.37\pm0.02)\times10^{-10}~{\rm erg~cm^{-2}~s^{-1}}$, respectively; uncertainties are statistical.

The GeV-peaked curved spectrum is typical of young LAT pulsars \citep{2023ApJ...958..191S}. The first dedicated LAT analysis used an exponentially cut off power law and obtained $\Gamma=1.5\pm0.1$, {an exponential cutoff energy of} $E_{\rm c}=2.4\pm0.3$~GeV, and {a flux above 100~MeV of} $(4.3\pm0.1)\times10^{-10}~{\rm erg~cm^{-2}~s^{-1}}$ \citep{2009ApJ...700.1059A}. The different parameterization and energy interval prevent a direct parameter-by-parameter comparison, but the phase-averaged energy flux is consistent with the earlier value.

The 45-d light curve in Fig.~\ref{fig:evolution} shows no significant long-term trend or persistent change at any glitch epoch. The zero-lag coefficient is ${\rm LCCF}(0)=0.103$, while the largest absolute coefficient is $|{\rm LCCF}|=0.198$ at $\tau=-180$~d. This value is below the 95 percent global threshold of {0.242}, and the $10\,000$ within-segment permutations give a lag-scan-corrected probability of $p_{\rm global}=0.138$. We therefore find no significant contemporaneous or lagged correlation between the phase-averaged GeV flux and the magnitude of the spin frequency derivative. Because the largest coefficient occurs at the boundary of the searched interval and is not significant, it is not interpreted as a measured delay. Variations much shorter than 45~d or below the LAT sensitivity remain unconstrained in this work.

\subsection{Phase-resolved spectra}
\label{sec:phase_spectrum}

\begin{figure*}
\centering
\includegraphics[width=\textwidth]{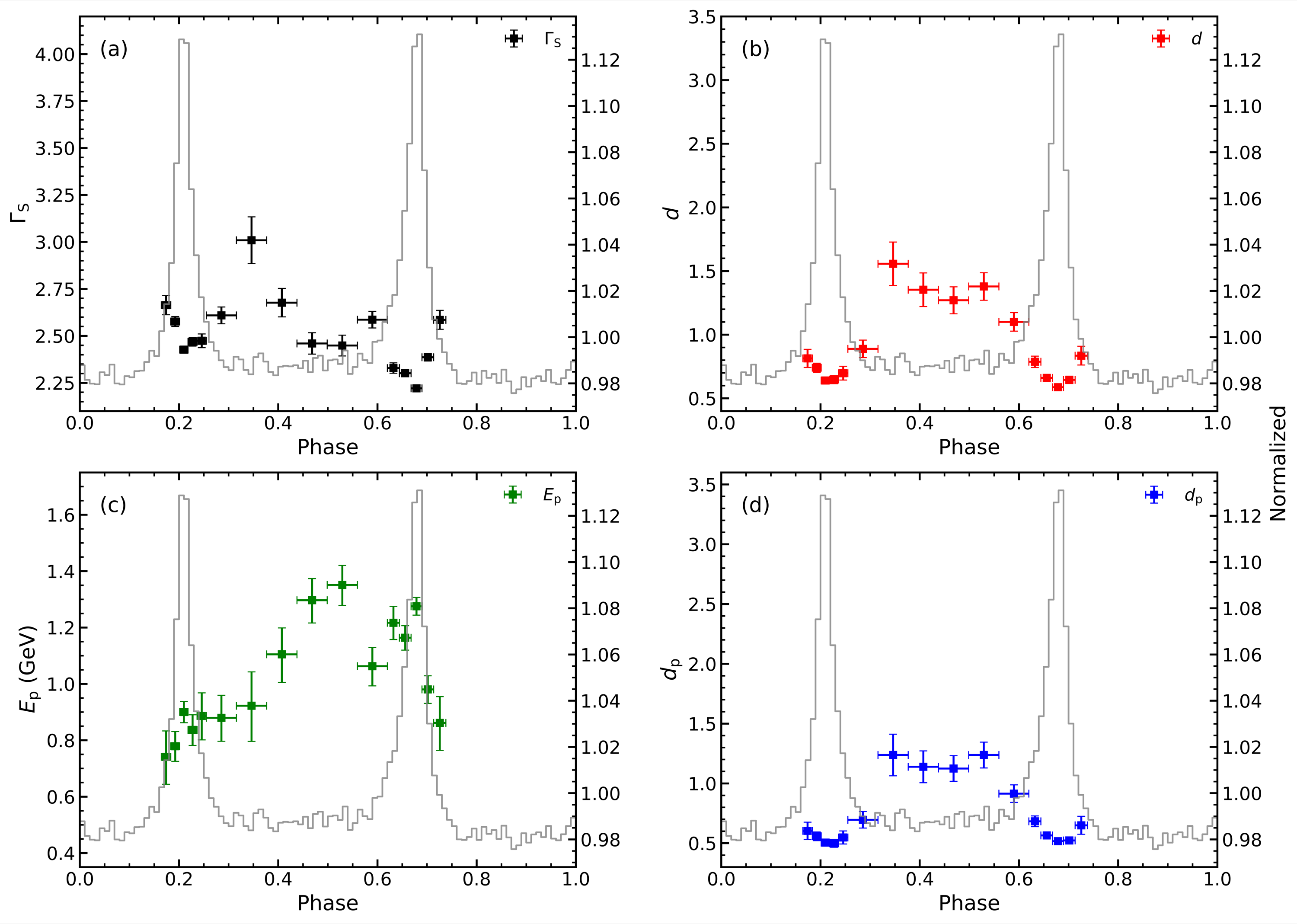}
\caption{Phase evolution of the fixed-$b$ PLEC4 spectral parameters. Panels (a)--(d) show $\Gamma_{\rm S}$, $d$, the SED peak energy $E_{\rm p}$, and the logarithmic curvature at the SED peak $d_{\rm p}$. The gray step curve is a normalized 0.2--100~GeV profile. Horizontal error bars show the phase-bin widths. The uncertainties on $E_{\rm p}$ and $d_{\rm p}$ were propagated from the one-dimensional errors of $\Gamma_{\rm S}$ and $d$ with $E_0$ and $b$ fixed.}
\label{fig:phase_spectral_evolution}
\end{figure*}

Figure~\ref{fig:phase_spectral_evolution} shows the narrow-bin evolution of $\Gamma_{\rm S}$, $d$, $E_{\rm p}$, and $d_{\rm p}$. { P1 hardens from its leading side toward its center, with $\Gamma_{\rm S}$ decreasing from $2.66\pm0.05$ to $2.43\pm0.02$ and the spectral peak energy $E_{\rm p}$ increasing. The bridge shows a more complex evolution: the spectrum is softest in its early portion, while $E_{\rm p}$ generally increases toward later phases before decreasing as P2 is approached. The middle portion of the bridge also has larger local peak curvature $d_{\rm p}$ than most of the two peak regions. Within P2, the spectrum is hardest and $E_{\rm p}$ is highest near the pulse center, followed by softening and a decrease in $E_{\rm p}$ toward the trailing side.}

{ Using the $W_{10}$ boundaries defined in Section~2.3, the pulse-integrated spectra show that P2 is harder and has a higher spectral peak energy than P1, while their local peak curvatures are consistent within the uncertainties (Table~\ref{tab:w10_peak_spectra}). The corresponding phase-averaged energy flux contributions from P1 and P2, denoted by $F_{\gamma,\rm P1}$ and $F_{\gamma,\rm P2}$, respectively, yield $F_{\gamma,\rm P2}/F_{\gamma,\rm P1}=1.3\pm0.1$, with the larger contribution from P2 partly reflecting its wider phase coverage. This ratio is consistent with that obtained by summing the narrow-bin contributions over the corresponding peak regions.}
\begin{table*}
\centering
\caption{{Pulse-integrated} $W_{10}$ peak spectra of the pulsed component. $d$ is the PLEC4 curvature parameter referenced to $E_0$, whereas $d_{\rm p}$ is the logarithmic curvature at the SED peak. Quoted errors are statistical $1\sigma$ uncertainties.}
\label{tab:w10_peak_spectra}
\begingroup
\footnotesize
\setlength{\tabcolsep}{5.0pt}
\renewcommand{\arraystretch}{1.08}
\begin{tabular*}{\textwidth}{@{\extracolsep{\fill}}lccccc@{}}
\hline
Region & Phase interval & $\Gamma_{\rm S}$ & $d$ & $E_{\rm p}$ (GeV) & $d_{\rm p}$\\
\hline
P1 $W_{10}$ & $[0.1610,0.2577)$ & $2.50\pm0.06$ & $0.70\pm0.07$ & $0.9\pm0.1$ & $0.54\pm0.08$\\
P2 $W_{10}$ & $[0.6175,0.7384)$ & $2.302\pm0.006$ & $0.65\pm0.03$ & $1.15\pm0.03$ & $0.56\pm0.03$\\
\hline
\end{tabular*}
\endgroup
\end{table*}

\section{Discussion}
\label{sect:discussion}

\subsection{Post-glitch recovery and vortex creep modeling}
\label{sec:vortex_creep}

We modeled the {G1--G4} spin down rate recoveries with the vortex creep prescription. G1 and G2 require a short-term exponential component plus a nonlinear creep response, { $\Delta\dot{\nu}_{\rm nl}(t)$}, while G3 {and G4 are modeled with} the nonlinear term alone. The model is
\begin{equation}
\dot{\nu}(t)=\dot{\nu}_0-\frac{I_{\rm e}}{I_{\rm c}}\frac{\Delta\nu}{\tau_{\rm e}}\exp\left(-\frac{t}{\tau_{\rm e}}\right)+\Delta\dot{\nu}_{\rm nl}(t),
\label{eq:creep_full}
\end{equation}
with
\begin{equation}
\begin{aligned}
\Delta\dot{\nu}_{\rm nl}(t)
&=\frac{I_{\rm a}}{I_{\rm c}}\dot{\nu}_0
\left[1-\frac{B(t)}{1-\exp(-t/\tau_{\rm nl})}\right],\\
B(t)
&=1-\frac{\tau_{\rm nl}}{t_0}
\ln\!\left\{1+
\left[\exp\left(\frac{t_0}{\tau_{\rm nl}}\right)-1\right]\right.\\[-0.2ex]
&\hspace{4.0em}\left.\times
\exp\left(-\frac{t}{\tau_{\rm nl}}\right)\right\}.
\end{aligned}
\label{eq:nonlinear_creep}
\end{equation}
$t$ is measured from the glitch epoch, $\dot{\nu}_0$ is the reference spin down rate entering the recovery model, and $\Delta\nu$ is the total instantaneous frequency change defined below equation~(\ref{eq:glitch_phase_model}). { For the linear response, $I_{\rm e}/I_{\rm c}$ is the effective moment of inertia fraction of the exponentially relaxing superfluid component, and $\tau_{\rm e}$ is its relaxation timescale. For the nonlinear response, $I_{\rm a}/I_{\rm c}$ is the nonlinear creep fraction defined in Section~2.2, $\tau_{\rm nl}$ is its relaxation timescale, and $t_0$ characterizes the waiting time for rebuilding the superfluid--crust rotational lag reduced by the glitch} \citep{1984ApJ...276..325A,1989ApJ...346..823A,2015IJMPD..2430008H,2022Univ....8..641Z}. Table~\ref{tab:creep_params} gives the event-specific posteriors.

\begin{table*}
\centering
\caption{Vortex creep parameters for {G1--G4 from independent recovery fits.} { Values are posterior medians with $1\sigma$ uncertainties.} { $\Delta t_{\rm next}$ is the interval between the epoch of each glitch and that of the next glitch.}}
\label{tab:creep_params}
\begingroup
\footnotesize
\setlength{\tabcolsep}{3.0pt}
\renewcommand{\arraystretch}{1.08}
\begin{tabular*}{\textwidth}{@{\extracolsep{\fill}}lccccccc@{}}
\hline
Glitch & $I_{\rm e}/I_{\rm c}$ ($10^{-3}$) & $\tau_{\rm e}$ (d) & $\tau_{\rm nl}$ (d) & $t_0$ (d) & $I_{\rm a}/I_{\rm c}$ ($10^{-3}$) & $\Delta t_{\rm next}$ (d) & $t_0/\Delta t_{\rm next}$\\
\hline
G1 & $6^{+3}_{-2}$ & $65\pm21$ & $38^{+34}_{-33}$ & $2010\pm30$ & $5.16\pm0.08$ & 2090 & $0.96\pm0.01$\\
G2 & $16\pm3$ & $110\pm20$ & $670^{+80}_{-100}$ & $1500^{+300}_{-200}$ & $7\pm1$ & 1468 & $1.0^{+0.2}_{-0.1}$\\
G3 & -- & -- & $30^{+60}_{-20}$ & $800^{+20}_{-50}$ & $5.6^{+0.5}_{-0.2}$ & 1621 & $0.49^{+0.02}_{-0.03}$\\
{G4} & {--} & {--} & $100^{+500}_{-90}$ & $2053^{+770}_{-800}$ & $5.9^{+9}_{-0.4}$ & {--} & {--}\\
\hline
\end{tabular*}
\endgroup
\end{table*}

We jointly fitted {G1--G4} with either independent $I_{\rm a}/I_{\rm c}$ values or one shared value, retaining event-specific $\tau_{\rm nl}$ and $t_0$ for all {four} events, together with event-specific $I_{\rm e}/I_{\rm c}$ and $\tau_{\rm e}$ for G1 and G2. { The log evidences are $\ln Z_{\rm shared}=2795.8\pm0.2$ and $\ln Z_{\rm independent}=2790.1\pm0.2$.} Defining $\Delta\ln Z\equiv\ln Z_{\rm shared}-\ln Z_{\rm independent}$, the shared model is favored by
\begin{equation}
\begin{aligned}
\Delta\ln Z&=5.7\pm0.3,\\
\left(\frac{I_{\rm a}}{I_{\rm c}}\right)_{\rm common}
&=(5.4\pm0.1)\times10^{-3}.
\end{aligned}
\label{eq:common_Ia}
\end{equation}
{ The corresponding Bayes factor is approximately 300, providing strong evidence for the shared-fraction model over independent fractions under the recovery model and priors.} The result supports repeated involvement of a similar effective nonlinear creep fraction even though the angular momentum transferred and the short-term linear coupling differ among events. It does not require the same {superfluid region} to participate in every glitch. The inferred common value, about $5\times10^{-3}$, is also of the same order as nonlinear creep fractions obtained for several recent Vela recoveries, although the Vela parameters remain event dependent \citep{2026PASA...43...25G}. PSR~J2021$+$3651 therefore combines a nearly common $I_{\rm a}/I_{\rm c}$ with a non-universal relation between $t_0$ and the next glitch. { Although G4 is included in the joint fit, its event-specific recovery timescales remain weakly constrained.}

{The local features in the G4 recovery become less pronounced when more TOAs are included in each nonoverlapping group. For the adopted grouping, the overall recovery trend can be described by the vortex creep model. The remaining features may arise from statistical fluctuations or unresolved timing variability, which cannot be distinguished with the present data.}

The transient term in equation~(\ref{eq:glitch_phase_model}) contributes $-(\Delta\nu_{\rm d}/\tau_{\rm d})\exp(-t/\tau_{\rm d})$ to $\dot{\nu}$, whereas the linear response term in equation~(\ref{eq:creep_full}) is $-(I_{\rm e}/I_{\rm c})(\Delta\nu/\tau_{\rm e})\exp(-t/\tau_{\rm e})$. If these two fitted exponentials describe the same effective relaxing component, matching their decay timescales and amplitudes gives
\begin{equation}
\begin{aligned}
\frac{I_{\rm e}}{I_{\rm c}}
&\simeq\frac{\Delta\nu_{\rm d}}{\Delta\nu}=Q,\\
\tau_{\rm e}&\simeq\tau_{\rm d}.
\end{aligned}
\label{eq:Q_Ie_relation}
\end{equation}
The fitted values are consistent with these approximate correspondences within their uncertainties. For G1, $Q=(6.1\pm0.7)\times10^{-3}$ agrees with $I_{\rm e}/I_{\rm c}=6^{+3}_{-2}\times10^{-3}$; for G2, $(12\pm2)\times10^{-3}$ is consistent with $(16\pm3)\times10^{-3}$. { $\tau_{\rm e}$ and $\tau_{\rm d}$} are also compatible within their broad uncertainties. This agreement is conditional rather than causal and is not statistically independent, because the two parameterizations are fitted to the same timing data and use the same measured $\Delta\nu$.

{ The fitted $t_0$ values} show why creep recovery cannot be used as a universal glitch clock. G1 and G2 give $t_0/\Delta t_{\rm next}=0.96\pm0.01$ and $1.0^{+0.2}_{-0.1}$, whereas G3 gives $0.49^{+0.02}_{-0.03}$: the fitted G3 { $t_0$ is about 800~d shorter than the interval to G4}. The comparison is retrospective, and the $t_0\pm3\tau_{\rm nl}$ expectation derived under idealized Vela-like assumptions need not identify the trigger region in this pulsar \citep{2022Univ....8..641Z,2026PASA...43...25G}. Multiple reservoirs or event-dependent vortex transport can separate completion of one region's recovery from the next large unpinning event.

The four glitches give a fractional activity
\begin{equation}
A_{\rm g}=\frac{1}{T_{\rm obs}}\sum_i\frac{\Delta\nu_i}{\nu_i}=(5\pm3)\times10^{-7}~{\rm yr^{-1}},
\label{eq:glitch_activity}
\end{equation}
for $T_{\rm obs}=17.80$~yr. The quoted finite-event uncertainty uses $\sigma_{A_{\rm g}}=T_{\rm obs}^{-1}[\sum_i(\Delta\nu_i/\nu_i)^2]^{1/2}$ \citep{2022MNRAS.510.4049B}. Angular-momentum conservation then requires
\begin{equation}
\begin{aligned}
\frac{I_{\rm res}}{I_{\rm c}}&\gtrsim\mathcal{G}_{\rm min},\\
\mathcal{G}_{\rm min}&\equiv\frac{\nu}{|\dot{\nu}|}A_{\rm g}=2\tau_{\rm c}A_{\rm g}\simeq1.7\times10^{-2},
\end{aligned}
\label{eq:reservoir_constraint}
\end{equation}
when entrainment is neglected \citep{2015IJMPD..2430008H,2022RPPh...85l6901A,2022MNRAS.510.4049B}. { $I_{\rm res}$ is the moment of inertia of the superfluid angular momentum reservoir supplying the glitches.} The corresponding finite-event scale is $0.9\times10^{-2}$, but $\mathcal{G}_{\rm min}$ is a lower-bound estimator rather than a Gaussian measurement. Its central value is numerically close to the mean $\sim1.8$ percent spin down reversal inferred for regularly glitching pulsars in the Jodrell Bank sample, although the present estimate is based on only four events \citep{2022MNRAS.510.4049B}. This long-term lower bound need not equal the event-specific $(I_{\rm e}+I_{\rm a})/I_{\rm c}$, because a single recovery reveals only the regions with resolved post-glitch signatures. Entrainment would increase the physical superfluid fraction required and can motivate participation beyond freely moving inner-crust neutrons \citep{2015IJMPD..2430008H,2022RPPh...85l6901A,2022Univ....8..641Z}.

{ Finally, neither the 45-d light curve nor the segmented LCCF analysis reveals a significant long-lived gamma-ray response to the rotational changes. A different manifestation of spin-down variability is provided by PSR B0540$-$69, whose pulsar wind nebula brightened in X-rays after a spin-down-rate transition, while its pulsed X-ray emission showed no detectable change \citep{2019NatAs...3.1122G}.} This favors an internal origin for the dominant rotational changes, while allowing short transients or weaker magnetospheric perturbations below the LAT sensitivity.

\subsection{Gamma-ray spectrum}
\label{sec:discussion_gamma_emission}

{The phase-averaged spectrum and double-peaked profile are characteristic of young energetic LAT pulsars. The peak separation and the persistence of P2 to higher energies are consistent with high-altitude caustic emission, in which aberration and photon time-of-flight effects concentrate radiation from extended field-line trajectories into narrow phase ranges \citep{2009ApJ...700.1059A,2010ApJ...709..605F,2023ApJ...958..191S}.}

{ The energy dependence of the profile and the spectral variations across phase in PSR~J2021$+$3651 resemble the behavior observed in other bright LAT pulsars. In particular, the increasing prominence of P2 relative to P1 is also seen in Vela \citep{2010ApJ...713..154A}, while both Vela and Geminga exhibit substantial phase dependence of their spectral parameters \citep{2010ApJ...713..154A,2010ApJ...720..272A}. The harder P2 spectrum in PSR~J2021$+$3651 is consistent with the 3PC population trend that, in common double-peaked profiles, the peak closer to the magnetic-pole crossing is generally softer \citep{2023ApJ...958..191S}. Our 0.2--100~GeV analysis further resolves spectral evolution across the bridge and reveals more pronounced trailing-side softening in P2 than in P1.}

The early LAT study established bridge emission at roughly 10 percent of the pulsed photon flux but did not resolve its internal spectrum \citep{2009ApJ...700.1059A}. A recent mechanism-independent phaseogram analysis likewise classified the Dragonfly bridge as a valley-floor-like component and emphasized that energy-dependent profile structure can arise from geometry and overlapping beam components without uniquely specifying the radiation mechanism \citep{2025MNRAS.541.2053Y}. The bridge therefore cannot be represented here by one uniform soft component or by a simple interpolation between the two integrated peak spectra. A natural qualitative interpretation is that successive phases sample different field-line bundles, emission altitudes, curvature radii, or overlapping caustic/current-sheet zones. Extended slot-gap and current-sheet calculations for Vela reproduce the decrease of P1 relative to P2 and the evolution of bridge emission by associating the two peaks with particle trajectories having different curvature radii and acceleration histories \citep{2022ApJ...925..184B}. The same class of geometry can accommodate the trends seen here, but the present spectra do not uniquely distinguish curvature radiation from synchro-curvature or current-sheet synchrotron emission \citep{2018NatAs...2..247T,2022ApJ...925..184B}. In particular, the $E_{\rm p}$ and $d_{\rm p}$ uncertainties omit the fitted $\Gamma_{\rm S}$--$d$ covariance, so their phase pattern should be interpreted as a descriptive pattern rather than a precision reconstruction of the local accelerator.

\section{Summary}
\label{sec:Summary}

We analyzed nearly 18~yr of 0.2--100~GeV LAT data for PSR~J2021$+$3651. Four large glitches are recovered, with $\Delta\nu/\nu_{\rm g}=(1.19$--$3.07)\times10^{-6}$ but permanent fractional spin down rate changes confined near $5\times10^{-3}$. {Bayesian model comparison strongly} favors a common effective nonlinear creep fraction for {G1--G4} {over independent fractions}, $I_{\rm a,common}/I_{\rm c}=(5.4\pm0.1)\times10^{-3}$ with $\Delta\ln Z=5.7\pm0.3$. The G1 and G2 values of $Q$ and $I_{\rm e}/I_{\rm c}$ are mutually consistent, while $t_0$ tracks the following glitch interval for G1 and G2 but not G3. The cumulative activity implies a minimum effective angular-momentum reservoir of about 1.7 percent without entrainment. { G4 is included in this common recovery framework, although its event-specific recovery timescales remain weakly constrained.} 

The phase-averaged PLEC4 spectrum has $\Gamma_{\rm S}=2.422\pm0.007$, $d=0.75\pm0.01$, and energy flux $(4.37\pm0.02)\times10^{-10}~{\rm erg~cm^{-2}~s^{-1}}$. The contemporaneous and lagged LCCF tests are not statistically significant. The {pulse-integrated} peak fits and the updated narrow-bin spectroscopy both show that P2 is harder and peaks at higher energy than P1, while the bridge has substantial internal evolution in $E_{\rm p}$ and $d_{\rm p}$ and the trailing side of P2 softens. {This work shows that successive glitches in this source likely involve a common effective moment of inertia fraction associated with superfluid regions undergoing nonlinear creep, while resolving spectral evolution within the pulse peaks and bridge.}

{ Future coordinated gamma-ray and X-ray observations around glitches would help test whether rotational changes are accompanied by transient radiative signatures. The enhanced X-ray Timing and Polarimetry mission (eXTP) will provide complementary capabilities for such studies \citep{2025SCPMA..6819502Z,2025SCPMA..6819505G}.}

\begin{acknowledgements}
This work was financially supported by the National Natural Science Foundation of China (12233006, 12373046, 12373051, and {12673057}), the Yunnan Provincial Foundation (202301AS070073), the National SKA Program of China (2022SKA0120101), and the International Partnership Program of the Chinese Academy of Sciences (No. 113111KYSB20190020). {We also acknowledge support from China's Space Origins Exploration Program. We used AI to assist with English language editing of this manuscript and take full responsibility for its content.} We acknowledge the use of Fermi-LAT data publicly available from the Fermi Science Support Center.
\end{acknowledgements}

\begin{contribution}

X.-A. Wang conducted the Fermi-LAT data reduction and analysis, including the spectral, timing, phase, and physical-model analyses, and wrote the manuscript. X.-H. Li, M.-Y. Ge, L. Ji, and Erbil G\"ugercino\u{g}lu provided guidance on the LAT spectral and timing analyses and assisted in resolving related issues. X.-H. Li, M.-Y. Ge, and Z.-J. Jiang conceived and supervised the research, provided funding support and critical insights during the analysis, and guided the project.

\end{contribution}

\facility{Fermi (LAT)}

\software{\texttt{Fermipy} \citep{2017ICRC...35..824W},
\texttt{Fermitools}, \texttt{TEMPO2} \citep{2006MNRAS.369..655H},
\texttt{dynesty} \citep{2020MNRAS.493.3132S},
\texttt{emcee} \citep{2013PASP..125..306F}, and \texttt{Astropy}}

\bibliography{paper}{}
\bibliographystyle{aasjournalv7.1}

\end{document}